\documentclass[sigconf, nonacm, pbalance]{acmart}

\usepackage{pvldb}%
\usepackage{tabularx}
\usepackage{pifont}
\newcommand{\cmark}{\ding{51}}
\newcommand{\xmark}{\ding{55}}
\newcommand{\pmark}{$\triangle$}
\usepackage{pifont}
\usepackage{enumitem}
\setlist{leftmargin=*}

\renewcommand\vldbdoi{XX.XX/XXX.XX}
\renewcommand\vldbpages{XXX-XXX}
\renewcommand\vldbavailabilityurl{https://github.com/emyluxw/EviCompose} 
\usepackage{multirow}
\usepackage[ruled,vlined,linesnumbered]{algorithm2e}

\SetCommentSty{mycommfont}

\begin{document}
\emergencystretch=3em

\title{EviCompose: Budget-Constrained Evidence Composition for Weak-Signal Risk Discovery over Long-Span, Cross-Session Histories}

\author{Xin Chen}
\affiliation{%
  \institution{Beijing Institute of Technology, Zhuhai}
  \country{}
}
\email{3220265463@bit.edu.cn}

\author{Zhongliang Zhou}
\affiliation{%
  \institution{Beijing Institute of Technology, Zhuhai}
  \country{}
}
\email{3220262949@bit.edu.cn}

\author{Weipeng Zhang}
\affiliation{%
  \institution{Shenzhen University}
  \country{}
}
\email{2553103005@mails.szu.edu.cn}

\author{Jiaxian Chen}
\affiliation{%
  \institution{Beijing Institute of Technology, Zhuhai}
  \country{}
}
\email{jxchen@bitzh.edu.cn}

\author{Sheng Wang}
\affiliation{%
  \institution{Guangdong Institute of Intelligence Science and Technology}
  \country{}
}
\email{Wangsheng@gdiist.cn}

\author{Jun Xu}
\affiliation{%
  \institution{Zhuhai Data Innovation Application Laboratory}
  \country{}
}
\email{xjql@qq.com}

\author{Donghui Wen}
\affiliation{%
  \institution{Zhuhai Data Innovation Application Laboratory}
  \country{}
}
\email{wendongyear@qq.com}

\author{Zhifan Hong}
\affiliation{%
  \institution{Zhuhai Data Innovation Application Laboratory}
  \country{}
}
\email{857359392@qq.com}

\author{Lu Chen}
\affiliation{%
  \institution{Zhuhai Data Innovation Application Laboratory}
  \country{}
}
\email{314092667@qq.com}

\author{Kecheng Huang}
\affiliation{%
  \institution{Beijing Institute of Technology, Zhuhai}
  \country{}
}
\email{hkc@bit.edu.cn}

\author{Yuan Liu}
\affiliation{%
  \institution{Beijing Institute of Technology, Zhuhai}
  \country{}
}
\email{6120150076@bitzh.edu.cn}

\author{Rui Mao}
\affiliation{%
  \institution{Shenzhen University}
  \country{}
}
\email{mao@szu.edu.cn}

\begin{abstract}

Large language models (LLMs) have greatly advanced signal discovery from large-scale text, enabling the detection of high-stakes risks on citizen service platforms. These signals are weak as their evidence is faint, scattered and easily overlooked, yet missing them can have severe consequences. Realizing weak signal discovery remains challenging. First, these platforms accumulate long-span, cross-session histories (LCHs), where the data are massive but risk evidence is extremely sparse: in our real-world dataset, a requester may return only after months and only 0.27\% of 745,488 source segments are confirmed risk evidence. Second, unlike major LLM providers, public-service organizations cannot scale model size and must operate under a limited token budget. Keeping more evidence leaves less room for the context needed to interpret it. Third, risk signals are often implicit. Each conversation may look benign alone, and risk emerges only when cues from distant sessions are read together with their local context, which further intensifies this competition. We formulate LCH context construction as a budget-constrained evidence composition problem with two coupled decisions: which segments to retain as evidence anchors and how much local context to preserve around each. We propose EviCompose, an informativeness-aware framework that uses learnable evidence queries to aggregate related segments across an LCH into latent evidence components. Experiments on a real-world dataset with 23,697 requesters show that EviCompose achieves the highest AUPRC with the least token usage compared to state-of-the-art selection and compression approaches.

\end{abstract}


\maketitle

\vldbtopmatter

\section{Introduction}
\label{sec:introduction}
Citizen service platforms, broadly analogous to municipal 311 services in North America~\cite{chatfield2018customer,chirigati2016data}, provide a standardized non-emergency channel through which citizens report public-service problems, file complaints, and request government assistance~\cite{b1,sukel2019multimodal}. As urban systems grow more complex~\cite{ji2022precision}, these platforms have also become an important sensor of public safety: hidden among large volumes of routine requests are early signs of high-stakes risks, such as self-harm intentions or escalating disputes. Large language models (LLMs) have made it feasible to read such large-scale text and surface these signals for human review~\cite{narayan2022can,shankar2025docetl,patel2025semantic}. However, the signals that matter most are often \emph{weak}: their evidence is weak, scattered across interactions and easily overlooked, yet missing them can lead to severe and irreversible consequences. In this paper, we aim to study how to discover such weak signals, a task that goes beyond classifying individual requests.

\begin{figure}[t]
    \centering
    \includegraphics[width=\columnwidth]{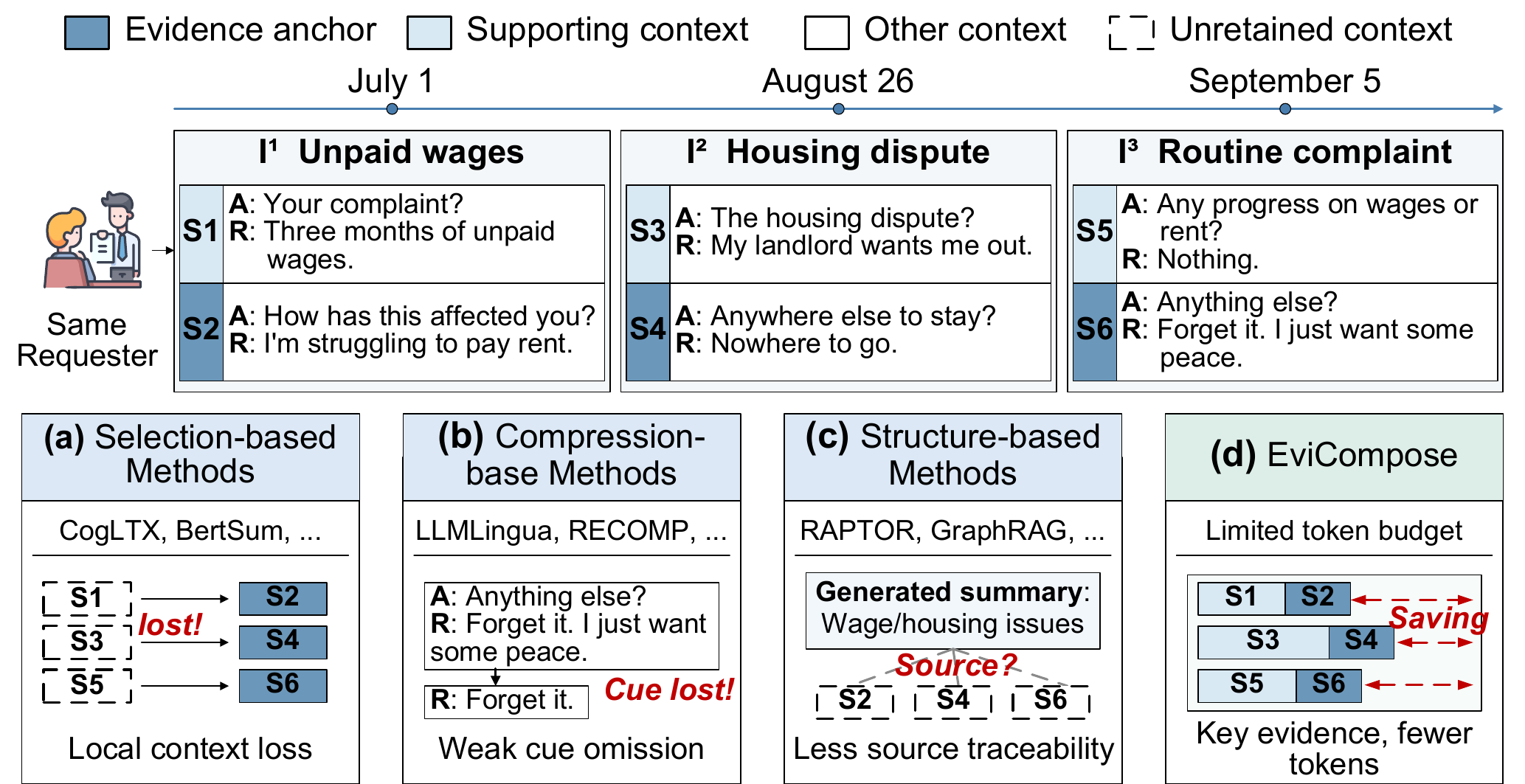}
    \caption{Budget-constrained evidence composition.}
\vspace{-0.5cm}
\Description{A requester reports unpaid wages, a later
housing dispute, and an ambiguous complaint. Four panels
illustrate selection, compression, structuring, and
EviCompose under a shared token budget.}
\label{fig:motivation}
\end{figure}

\subsection{Critical Issues}

Realizing weak signal discovery on these platforms is challenging for three reasons. 

\textbf{First, the data are massive, but risk evidence is extremely sparse.} Because citizens interact with the platform repeatedly, each requester accumulates a \emph{long-span, cross-session history} (LCH). In our real-world dataset, a requester may return only after months, and 23,697 requesters together produce 745,488 source segments. Yet only 409 requesters (1.73\%) are labeled as risk-positive, and merely 2,041 segments (0.27\%) are confirmed risk evidence. This is consistent with Zhao et al.~\cite{zhao2026discursive}, who find self-harm-related discourse in only about 0.2\% of citizen complaints. Feeding an entire LCH to an LLM is both costly and counterproductive, since LLMs struggle to use information buried in long inputs~\cite{liu2024lost,bai2024longbench}.

\textbf{Second, the token budget is limited.} Unlike major LLM providers, public-service organizations cannot simply scale up model size. Citizen records are highly sensitive, and sharing them with external platforms such as third-party LLM providers requires lengthy confidentiality reviews that are rarely approved. In practice, administrations therefore store and process such data on premises, where limited infrastructure and data engineering capacity make it difficult to expand computing resources or deploy larger models. Consequently, context construction must operate under a limited token budget, creating a direct competition: Allocating more tokens to evidence retention leaves fewer tokens available for the context needed to interpret it.

\textbf{Third, risk signals are often implicit.} Each conversation may look benign on its own, and risk emerges only when cues from distant sessions are read together with their local context. As illustrated in Figure~\ref{fig:motivation}, a requester first complains about unpaid wages, months later reports a housing dispute, and later still makes a remark that appears to be an ordinary complaint; only when these sessions and their surrounding dialogue are read together does the risk become apparent. Recognizing such a signal requires both the distant cues and the local context around each, which further intensifies the competition for the budget. Studies on mental-health risk detection have shown the value of temporal observations~\cite{losada2016test,losada2017erisk,de2013predicting}, and conversational models capture  dependencies among utterances~\cite{majumder2019dialoguernn,ghosal2019dialoguegcn,shen2021directed}. However,  how to compose scattered evidence and its local context into a budget-constrained input remains unsolved.

{\noindent $\bullet$ \bf Design challenges.} Existing long-context methods reduce input length in three main ways, each of which covers only one side of this competition.  As shown in Figure~\ref{fig:motivation} (a), \emph{Selection} approaches, such as CogLTX, BertSum, and SAGE~\cite{ding2020cogltx,liu2019text,zhang2025sage}, retain salient text units, but they largely score units individually and discard the surrounding context that makes an implicit cue interpretable.
 \emph{Compression} approaches shown in Figure~\ref{fig:motivation}(b), such as Selective Context and the LLMLingua family~\cite{li2023compressing,jiang2023llmlingua,pan2024llmlingua,jiang2024longllmlingua}, as well as RECOMP and StreamingDialogue~\cite{xu2024recomp,li2024streamingdialogue}, shorten inputs at the token, sentence or dialogue level, but they tend to remove weak cues whose surface form appears routine or redundant. 
\emph{Structuring} approaches in Figure~\ref{fig:motivation}(c), such as RAPTOR and GraphRAG~\cite{sarthi2024raptor,edge2024local,zhou2025graphrag}, organize information hierarchically or as graphs, but their abstractive summaries replace source text and thus lose the traceable evidence that human reviewers rely on. 
None of these approaches explicitly decides, under a single budget, which evidence to keep and how much context to keep with it.

\subsection{Our Solution}
We argue that LCH context construction should be treated as a problem of \emph{evidence composition} rather than pure selection or compression.  As illustrated in Figure~\ref{fig:motivation}(d), we formulate it as a \emph{budget-constrained evidence composition problem} with two coupled decisions: \emph{which} segments to retain as evidence anchors, and \emph{how much} local context to preserve around each. The two decisions are coupled because they draw on the same budget and the value of one depends on the other. A further observation guides our design: the informativeness of a segment cannot be reliably judged in isolation, because a weak cue becomes informative only in light of related cues elsewhere in the history.

Based on this insight, we propose \textbf{EviCompose}, an informative-ness-aware framework for evidence composition over LCHs. To address sparse and implicit evidence, EviCompose uses learnable evidence queries to aggregate related segments across an LCH into latent evidence components. We estimate informativeness at the component level where scattered cues can be assessed jointly. These estimates are then projected back onto source segments to identify evidence anchors, so that the original text is preserved for human review. To resolve the budget competition, a greedy allocation strategy compares, by estimated evidence value per token, the options of retaining a new anchor and expanding the nested context window of an existing one. It stops once the remaining candidates carry little estimated value, without necessarily exhausting the token budget. Finally, the selected segments are deduplicated and restored to chronological order, yielding
a compact LCH context for downstream risk identification.

We implement a fully-operational prototype of EviCompose and evaluate it on a real-world dataset of 23,697 requesters under four token budgets, measuring both downstream risk identification and the preservation of confirmed evidence. EviCompose achieves the highest AUPRC under every budget while using the fewest tokens among all compared methods. At each budget, EviCompose improves AUPRC by 3.70 to 5.93 percentage points over the strongest baseline while using 22.5\% to 55.2\% fewer tokens, and retains the most confirmed evidence under the two tightest budgets. The main contributions of this paper are as follows:
\begin{itemize}
\item We identify weak signal discovery over long-span, cross-session histories as a practical yet underexplored problem on citizen service platforms, and formulate LCH context construction as a budget-constrained \textbf{evidence composition} problem with two coupled decisions: evidence anchor selection and local context preservation.
\item We propose \textbf{EviCompose}, which aggregates scattered segments into latent evidence components through learnable evidence queries, estimates informativeness at the component level, and allocates the budget between anchors and their local context by estimated value per token.
\item We conduct extensive experiments on a large-scale real-world dataset, showing that \textbf{EviCompose} outperforms state-of-the-art selection and compression methods in AUPRC while using fewer tokens. We further analyze its component designs and computational efficiency.
\end{itemize}

The remainder of this paper is organized as follows. Section~\ref{sec:preliminaries} describes the platform's data model and formulates the problem. Section~\ref{sec::related} analyzes the state-of-the-art methods and why evidence composition is essential.
Section~\ref{sec:design} presents EviCompose. Section~\ref{sec:experiments} reports the experimental results and Section~\ref{sec:conclusion} concludes the paper.

\section{Background and Data Model}
\label{sec:preliminaries}
\begin{figure}[t]
    \centering
    \includegraphics[width=\columnwidth]
        {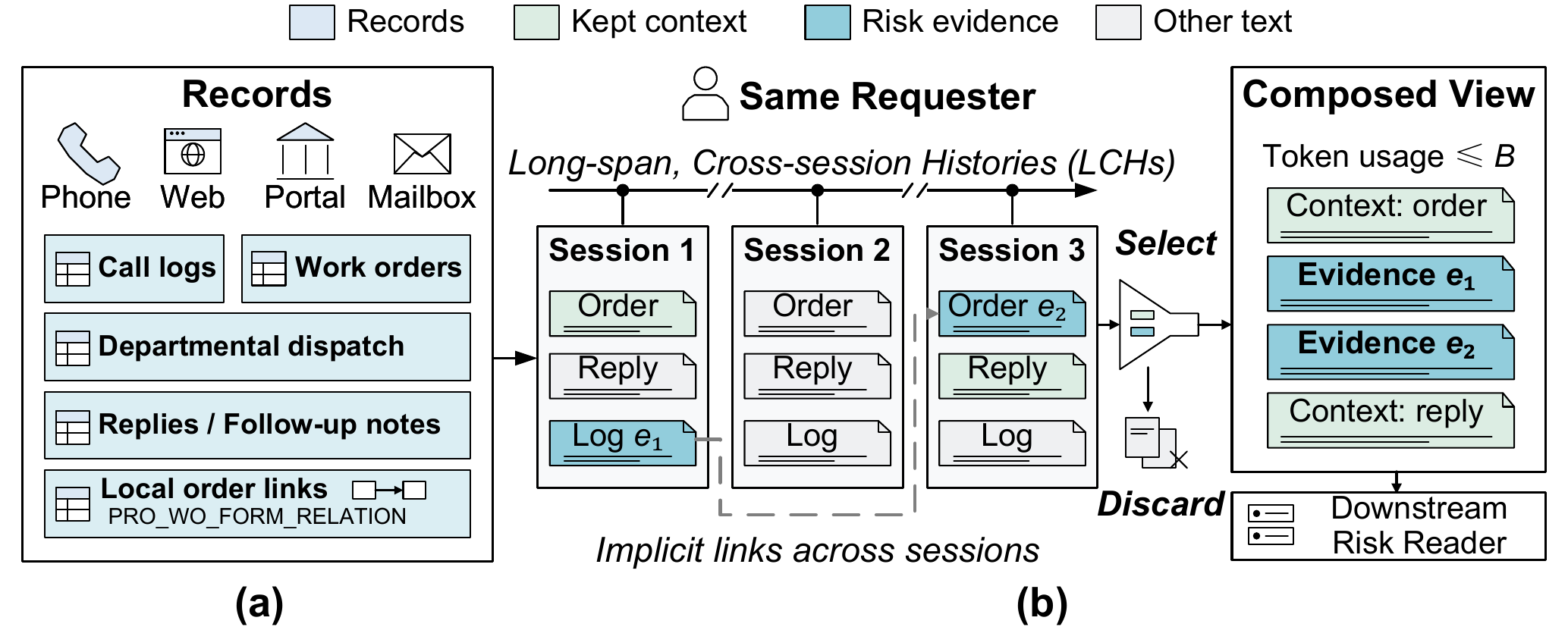}
        \caption{ (a) Operational data model. (b) A composed view derived from selected long-span, cross-session histories.}
    \label{fig:background}
\end{figure}

Citizen service platforms are unified non-emergency channels through which citizens and enterprises consult, complain, report and make suggestions to local government. The platform we study has operated since 2013 and consolidates telephone, web, online-portal and mayor's-mailbox requests into a single back end. Each request is recorded by an agent as a \emph{work order}, classified under a hierarchical catalog of service items, dispatched to one or more functional departments, handled under statutory deadlines (with possible extension, return, or supervision), and closed after a reply and a satisfaction survey. Figure~\ref{fig:background} illustrates the platform's operational records and the construction of a budget-constrained LCH for the same requester.

\subsection{Operational Data Model}
\label{sec:bg-schema}

The platform is backed by a relational database (e.g., MySQL) designed for transactional workflow processing. Table~\ref{tab:schema} lists the relations that hold requester-related content. Three properties of this schema shape our problem.

\begin{table}[t]
  \caption{Core relations of the platform.}
  \label{tab:schema}
  \footnotesize
  \scalebox{0.85}{
  \begin{tabularx}{\columnwidth}{@{}p{0.40\columnwidth}>{\raggedright\arraybackslash}p{0.26\columnwidth}>{\raggedright\arraybackslash}X@{}}
    \toprule[1pt]
    \textbf{Relation} & \textbf{Granularity} & \textbf{Free text} \\
    \midrule[1pt]
    \texttt{T\_CCF\_CALLLIST}       & call                 & call content \\
    \texttt{PRO\_WO\_FORM(\_FINISH)} & work order           & title, content, result \\
    \texttt{PRO\_WO\_BRANCH}        & departmental dispatch & reply, return reason \\
    \texttt{PRO\_IDEA\_CONTENT}\newline\texttt{PRO\_MULTI\_RECORD}
                                    & note, reply, call  \newline note, reply, call & content \\
    \texttt{PRO\_WO\_FORM\_RELATION} & order--order link    & -- \\
    \bottomrule[1pt]
  \end{tabularx}}
\end{table}

\textbf{Workflow-centric.} Work-order is the primary entity. Status codes, deadlines, and supervision flags serve dispatching and accountability auditing. There is no first-class requester entity: requesters are identified only indirectly through caller numbers or contact phones, which may differ across channels and over time. Active and closed orders are also stored separately. Reconstructing a requester's history therefore requires entity resolution and multi-way joins across call logs, orders, departmental sub-orders, and notes.

\textbf{Explicit links are local.}
\texttt{PRO\_WO\_FORM\_RELATION} records links created by agents during processing (e.g., reminders, duplicates, supervision). These links capture short-range continuity on the \emph{same} issue. They miss semantic connections between seemingly unrelated requests months apart, which is precisely where implicit risks emerge.

\textbf{Evidence is textual and fragmented.}
Risk-relevant content resides in free-text attributes written by different roles at different stages: the agent's summary of the requester's account, departmental replies, return reasons and follow-up notes. A single interaction is thus scattered across rows of several relations, and much of the text is formulaic. Structured attributes (e.g., item type, tags, satisfaction scores) serve routing and KPI reporting and rarely encode risk directly.

\subsection{Long-span, Cross-session Histories (LCHs)}
\label{sec:bg-lch}

We define a \emph{session} as all records tied to one contact event, including (1) the resulting work order, (2) its departmental handling, and (3) its follow-ups. We linearize each session's text into \emph{segments} and
order a requester's sessions chronologically to form a long-span, cross-session history (LCH). Our dataset contains 23,697 requesters and 745,488 segments; consecutive sessions are often months apart, and only 0.27\% of segments are confirmed risk evidence.

Building an LCH resembles materializing a per-entity view over a normalized operational schema, but the consumer is a downstream model with a fixed context budget. Because the records contain personal information subject to data-governance rules, public-service organizations typically deploy models on premises and cannot freely scale model size or token usage. The view therefore cannot be a lossless join result. It must be \emph{composed}: we must decide which segments to retain as evidence and how much surrounding context to keep with each. Section~\ref{subsec:problem} formalizes this as a budget-constrained evidence composition problem.

 \begin{table*}[t]
  \caption{Design comparison of context-construction methods for
  long-span cross-session histories (LCHs).
  \cmark: supported; \pmark: partially, or only by some members;
  \xmark: not supported; --: not applicable.
  \emph{Q-free}: no explicit query required;
  \emph{X-sess.}: models evidence across sessions;
  \emph{Adapt.}: adapts the context kept around each selected unit;
  \emph{Verb.}: output is verbatim source text usable by a separate reader.}
  \label{tab:related}
  \footnotesize
  \setlength{\tabcolsep}{3pt}
  \begin{tabularx}{\textwidth}{@{}>{\raggedright\arraybackslash}p{3.3cm}
      l c c c l c l >{\raggedright\arraybackslash}X@{}}
    \toprule[1pt]
    & \multicolumn{3}{c}{\textbf{Which evidence}}
    & \multicolumn{2}{c}{\textbf{How much context}}
    & \multicolumn{2}{c}{\textbf{Output \& training}} & \\
    \cmidrule(lr){2-4}\cmidrule(lr){5-6}\cmidrule(lr){7-8}
    \textbf{Method family} & Unit & Q-free & X-sess. & Adapt. & Budget
    & Verb. & Sup. & \textbf{Limitation on LCHs} \\
    \midrule[1pt]
    \multicolumn{9}{@{}l}{\textit{Longitudinal risk detection}} \\
    Truncation~\cite{sawhney2020time}
      & post & \cmark & \pmark & \xmark & fixed window & \cmark & --
      & Discards earlier sessions, where evidence often lies. \\
    Hierarchical encoding~\cite{sawhney2021towards}
      & post & \cmark & \cmark & \xmark & none & \xmark & label
      & Yields no text for a separate reader; cost grows with history. \\
    History reduction~\cite{zhang2022psychiatric,zogan2021depressionnet,parapar2025overview}
      & post/summary & \pmark & \cmark & \xmark & fixed & \pmark & label
      & Templates act as queries; summaries may paraphrase away rare cues. \\
    Conversational models~\cite{majumder2019dialoguernn,ghosal2019dialoguegcn,shen2021directed}
      & utterance & \cmark & \xmark & \xmark & none & -- & utt.\ label
      & Limited to dependencies within one conversation. \\
    \midrule
    \multicolumn{9}{@{}l}{\textit{Context selection and compression under token budgets}} \\
    Dense retrieval~\cite{multi2024m3}
      & chunk & \xmark & \xmark & \xmark & top-$k$ & \cmark & pretrained
      & Risk identification has no explicit query. \\
    Adaptive retrieval~\cite{zhang2025sage,taguchi2025efficient}
      & chunk & \xmark & \xmark & \xmark & adapt.\ count & \cmark & pretrained
      & Adapts how many chunks, not how much context around each. \\
    Budgeted optimization~\cite{lin2010multi,wang2026carrot}
      & sent./chunk & \pmark & \xmark & \xmark & fill budget & \cmark & --
      & Fixed-size units; the budget is a target to fill. \\
    CogLTX~\cite{ding2020cogltx}
      & block & \pmark & \xmark & \xmark & fill 512 & \cmark & label
      & Fixed-size blocks fill a fixed working memory. \\
    Extractive compressors~\cite{xu2024recomp,hwang2025exit,liu2019text}
      & sentence & \pmark & \xmark & \xmark & top-$k$/thr. & \cmark & utility/evid.
      & Isolated sentences lose surrounding dialogue turns. \\
    Token pruning~\cite{li2023compressing,jiang2023llmlingua,pan2024llmlingua,jiang2024longllmlingua}
      & token & \pmark & \xmark & \xmark & ratio & \pmark & --/distilled
      & Breaks turn structure; perplexity is a weak proxy for risk. \\
    Latent compression~\cite{zhang2025long,li2024streamingdialogue}
      & activation & \cmark & \pmark & \xmark & ratio & \xmark & LM loss
      & Context lives inside one model; not reusable or auditable. \\
    Multi-granularity~\cite{zhong2025mix,jin2025hierarchical,sarthi2024raptor,edge2024local,yue2026hypermem}
      & multi-level & \xmark & \pmark & \pmark & fixed & \pmark & varies
      & Granularity is chosen per query or level, not per evidence. \\
    \midrule
    \multicolumn{9}{@{}l}{\textit{Weakly supervised evidence scoring}} \\
    Attention-based MIL~\cite{ilse2018attention,angelidis2018multiple}
      & instance & \cmark & \xmark & \xmark & none & -- & bag label
      & Scores instances but builds no context. \\
    Rationale extraction~\cite{lei2016rationalizing,jain2020learning,paranjape2020information}
      & token/span & \cmark & \xmark & \xmark & sparsity prior & \cmark & label (+rat.)
      & Single document; length set by a regularizer, not a reader budget. \\
    \midrule
    \textbf{EviCompose (ours)}
      & anchor+ctx & \cmark & \cmark & \cmark & upper bound & \cmark & label+evid.
      & -- \\
    \bottomrule[1pt]
  \end{tabularx}
\end{table*}

\subsection{Problem Formulation}
\label{subsec:problem}
For requester $i$, let $\mathcal H_i=\langle I_i^{(1)},\ldots,I_i^{(L_i)}\rangle$ denote the chronologically ordered interactions (i.e., sessions) recorded for that requester in the dataset. An LCH may contain a single interaction ($L_i=1$) or several interactions that can be months apart. Each interaction contains an ordered sequence of original source segments. A source segment is a data unit supplied by the dataset and may contain multiple speaker utterances; it is not necessarily a sentence or a single conversational turn. Evidence annotations and the composition defined below both operate on complete source segments.

Flattening these interactions while preserving their order yields $\langle S_{i1},\ldots,S_{iM_i}\rangle$, where $M_i$ is the total number of source segments. For each segment index $v$, we retain its interaction
index $m_i(v)\in\{1,\ldots,L_i\}$, its position $j_i(v)$ within that interaction, and the interaction timestamp when available. These mappings distinguish adjacency within an interaction from adjacency across interaction boundaries. For a radius $\ell\geq0$, the local context window around segment $v$ is
\begin{equation}
    \mathcal U_{iv}^{(\ell)}
    =\left\{u\in\{1,\ldots,M_i\}:
    \begin{aligned}
        &m_i(u)=m_i(v),\\
        &|j_i(u)-j_i(v)|\leq\ell
    \end{aligned}
    \right\}.
    \label{eq:prelim_window}
\end{equation}
Windows are nested in $\ell$, and $\mathcal U_{iv}^{(0)}=\{v\}$. Because a window stays within the interaction of $v$, segments from another interaction never enter it as local context, even when they are adjacent in the flattened sequence.
Each history has a requester-level risk label $y_i\in\{0,1\}$. Our task is retrospective identification, with one prediction per requester from the complete recorded history. The prediction is made by a downstream classifier, which we call the reader. Its input is a context composed from the original source segments of $\mathcal H_i$ under a token budget.

Risk cues are often implicit, so a retained segment may need neighboring segments from its interaction to be interpreted. Composition therefore involves two decisions, namely which segments to retain as {\tt evidence anchors} and how much local context to keep around each anchor. We describe both with one value per segment, $\ell_{iv}\in\{-1,0,\ldots,\ell_{\max}\}$, where $\ell_{\max}$ is the largest radius considered ($\ell_{\max}=1$ in our experiments). A segment with $\ell_{iv}\geq0$ is an evidence anchor with context radius $\ell_{iv}$, and $\ell_{iv}=-1$ indicates that $v$ is not an anchor. Setting $\mathcal U_{iv}^{(-1)}=\emptyset$, the retained source set and the composed context are
\begin{equation}
    \begin{aligned}
        \mathcal S_i&=\bigcup_{v=1}^{M_i}\mathcal U_{iv}^{(\ell_{iv})},\\
        \widetilde{\mathcal H}_i&=\operatorname{Serialize}(\mathcal S_i),
        \qquad
        \operatorname{Len}(\widetilde{\mathcal H}_i)\leq B_i.
    \end{aligned}
    \label{eq:prelim_composition}
\end{equation}
Here, $\operatorname{Serialize}$ concatenates the selected complete source segments in their original order, without duplication or text modification. $\operatorname{Len}$ counts tokens using the reader's tokenizer, including newline separators and special tokens. $B_i$ is the effective budget for requester $i$, derived from a nominal budget shared by all compared methods. It bounds the length of the composed context, and a composition need not reach it.
 The two decisions draw on the same budget. Adding an anchor extends coverage to another part of the history, possibly another interaction, whereas enlarging a radius keeps more of the conversation around an anchor
that is already retained. Since $\operatorname{Len}$ is computed on the serialized union, a segment shared by overlapping windows is counted once. Selecting segments independently corresponds to $\ell_{iv}\in\{-1,0\}$ for
all $v$, and fixed-window selection assigns the same radius to every anchor. We aim to choose anchors in a single allocation under $B_i$ and may stop before budget is filled.

A composition method outputs only $\widetilde{\mathcal H}_i$, and the reader maps it to a requester-level risk score. The reader architecture is the same for all methods, but its parameters are trained separately on the
contexts composed by each method under each budget. We evaluate classification quality and the retention of confirmed source evidence separately. Each history carries $y_i$ and partial segment-level evidence annotations.
Let $e_{iv}=1$ if segment $v$ of requester $i$ is annotated as confirmed risk evidence and $e_{iv}=0$ otherwise, and let $\mathcal E_i=\{v:e_{iv}=1\}$. Segments with $e_{iv}=0$ include both uncertain and unannotated segments, and neither group is treated as verified negative evidence. Requester labels and evidence annotations supervise training and are used for evaluation. They are not inputs to composition or prediction at inference, which use only the source text, the interaction metadata, and $B_i$.

\section{Why Is Composition Essential?}
\label{sec::related}
\textbf{Risk identification from longitudinal text.}
Most work on user-level risk identification from longitudinal text uses
social media. Prior studies examine behavioral and linguistic signals of
depression~\cite{de2013predicting}, sequential early risk detection over
chronologically ordered writings~\cite{losada2016test,losada2017erisk},
fine-grained temporal changes within user
timelines~\cite{tsakalidis2022identifying}, and
supporting-evidence identification~\cite{chim2024overview}. To handle
long histories, existing methods truncate them~\cite{sawhney2020time},
encode posts separately and aggregate them
hierarchically~\cite{sawhney2021towards}, or reduce
the history before classification through template
matching~\cite{zhang2022psychiatric}, summarization~\cite{zogan2021depressionnet},
or LLM-based compression~\cite{parapar2025overview}.
Public-service histories are different. They consist of transcribed
multi-turn conversations spanning long periods, and risk cues are
embedded in routine service exchanges. Zhao et
al.~\cite{zhao2026discursive} study self-harm-related threats in
\emph{individual} complaint calls. Conversational
models~\cite{majumder2019dialoguernn,ghosal2019dialoguegcn,shen2021directed}
capture utterance dependencies within a single conversation. In
contrast, EviCompose composes budget-constrained contexts from
cross-session histories. It accounts for both evidence spread across
interactions and conversational context within each interaction.

\textbf{Context selection and compression under token budgets.}
Retrieval-based methods rank chunks by query
relevance~\cite{multi2024m3,wang2021milvus}. SAGE~\cite{zhang2025sage} and
Adaptive-k~\cite{taguchi2025efficient} adapt the number of retrieved
chunks using reranker score gaps or similarity distributions.
CARROT~\cite{wang2026carrot} casts retrieval as cost-constrained
optimization over chunk combinations with non-additive utility.
Budgeted selection by gain per unit cost dates back to extractive
summarization~\cite{lin2010multi}.
Learned extractive selectors keep the source text but are trained from
task signals. CogLTX~\cite{ding2020cogltx} fills a 512-token working
memory using block labels derived by intervention. RECOMP~\cite{xu2024recomp},
EXIT~\cite{hwang2025exit}, and BertSum~\cite{liu2019text} score
sentences by downstream utility, evidence supervision, and generic
salience, respectively.
Compression methods prune low-information
tokens~\cite{li2023compressing,jiang2023llmlingua,pan2024llmlingua,jiang2024longllmlingua}
or encode context into activations or attention
sinks~\cite{zhang2025long,li2024streamingdialogue,zhang2025pqcache}. In the latter case,
the compressed context exists only inside the model that reads it.
Another line varies context granularity through nested chunk
sizes~\cite{zhong2025mix}, document hierarchies~\cite{jin2025hierarchical},
recursive or community summaries~\cite{sarthi2024raptor,edge2024local,zhou2025graphrag},
or topic--episode--fact memory for dialogues~\cite{yue2026hypermem}.
Even after selection, long inputs and mid-context placement still
degrade model performance~\cite{bai2024longbench,liu2024lost}.

\begin{figure}[t]
    \centering
    \includegraphics[width=\columnwidth]
        {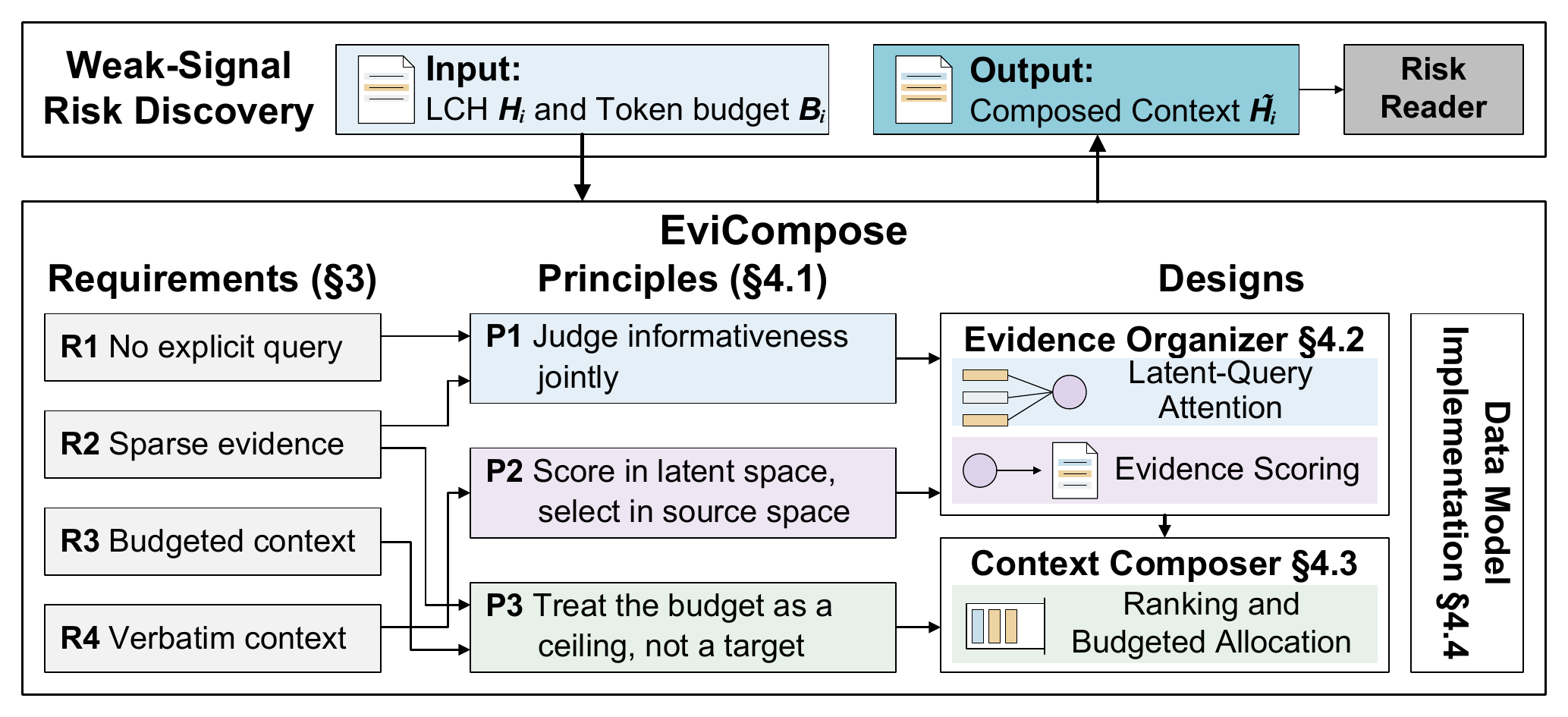}
        \caption{Overview of EviCompose.}
        \vspace{-0.6cm}
    \label{fig:overview}
\end{figure}

EviCompose is closest to CogLTX and SAGE. Like CogLTX, it learns which source segments to keep and restores them to source order. Like SAGE and Adaptive-k, it does not use a fixed amount of context. Unlike these methods, it allocates a single budget jointly over two decisions: which segments to retain as evidence anchors, and how far to expand each anchor within its interaction. It compares these options by estimated value per token. Selection stops once the retained segments cover a fixed share of the learned evidence priority, so the budget is an upper limit rather than a target. No explicit query is required. The evidence queries are learned and conditioned on the latest interaction, trained with requester-level labels and confirmed-evidence annotations, and the output remains verbatim source text.

\textbf{Latent-query attention and weakly supervised evidence scoring.}
Learned-query attention appears in structured
self-attention~\cite{lin2017structured}, Set
Transformer~\cite{lee2019set}, Perceiver~\cite{jaegle2021perceiver}, and
BLIP-2~\cite{li2023blip}. These models normalize each query's attention
over the inputs. Slot Attention~\cite{locatello2020object} instead
normalizes over slots, so that slots compete for each input. EviCompose
follows the former design, which lets several queries assign weight to
the same segment. However, whereas these architectures output latent
vectors, EviCompose combines the attention weights with component
weights to rank the original segments for retention.
Learning segment priorities from requester-level labels relates to
multiple-instance learning~\cite{ilse2018attention,angelidis2018multiple}
and rationale
extraction~\cite{lei2016rationalizing,jain2020learning,paranjape2020information};
ERASER~\cite{deyoung2020eraser} evaluates such rationales against human
annotations. Because whether attention can serve as explanation is
debated~\cite{jain2019attention,wiegreffe2019attention}, we do not treat
the learned priorities as explanations. Instead, we supervise them with
confirmed evidence and evaluate the composed context by Evidence Recall.
Moreover, these methods mostly select tokens or sentences within a
single document. In our setting, each bag is a multi-session history,
and the selected text must fit a fixed token budget for a separately
trained reader.

Table~\ref{tab:related} summarizes these design choices. Risk
identification over LCHs imposes four requirements at once.

{\bf R1.} There is no explicit query, since the risk itself is unknown.

{\bf R2.} Evidence is sparse (0.27\% of segments) and spread across sessions
that are often months apart.

{\bf R3.} An isolated segment is often ambiguous: a cue embedded in a routine
exchange becomes interpretable only with the surrounding turns of the
same interaction, yet expanding every segment wastes the budget on
formulaic text.

{\bf R4.} The context must remain verbatim, so that a separately deployed
reader can consume it and analysts can audit it.

\begin{figure*}[t]
    \centering
    \includegraphics[width=\textwidth]{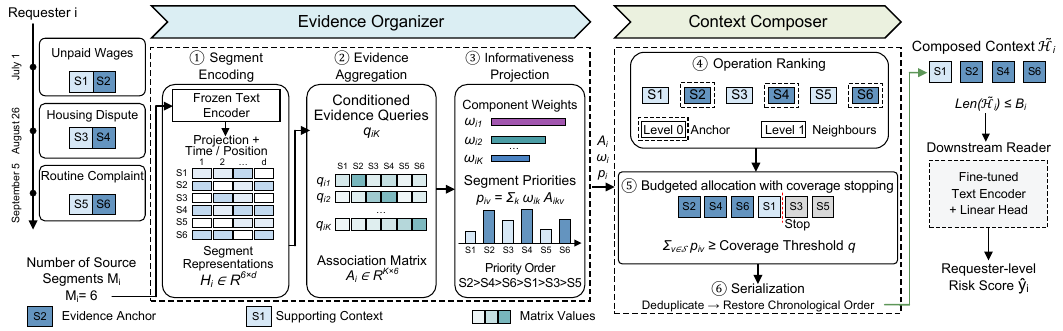}
   \caption{Workflow of EviCompose. The Organizer derives source preservation priorities, and the Composer selects anchors and local context under a shared token budget. The output is a compact source context for downstream risk prediction.}
    \label{fig:framework}
\end{figure*}

Each existing family satisfies only a subset of these requirements.
Selection-oriented methods decide \emph{which} units to keep but fix
their size. Granularity-oriented methods vary \emph{how much} context
to keep, but per query or per level rather than per evidence item.
Compression methods meet the budget at the cost of verbatim text.
These two decisions interact. The value of an anchor depends on the
context kept around it, and every token spent on context competes with
additional anchors under the same budget. Making them separately is
therefore suboptimal. EviCompose treats context construction as
\emph{composition}: it jointly selects evidence anchors and their local
expansions under a single budget, which it treats as an upper bound
rather than a target.

\section{EviCompose Design}
\label{sec:design}
EviCompose composes a compact, verbatim context from an LCH in two stages. We first give an overview of its design and workflow (\S\ref{sec:overview}), then present the Organizer (\S\ref{sec:organizer}) and the Composer (\S\ref{sec:composer}), and finally describe training, inference and cost (\S\ref{sec:cost}).

\subsection{Overview}
\label{sec:overview}

\textbf{Design principles.}
As shown in Figure~\ref{fig:overview}, EviCompose follows three principles derived from the requirements in Section~\ref{sec::related}.

\begin{itemize}
\item \textbf{P1: Judge informativeness jointly} ({\bf R1, R2}).
A weak cue becomes informative only alongside related cues elsewhere in the history, and no explicit query is available to define what is related. EviCompose therefore learns evidence queries that attend over the entire LCH. It estimates informativeness for groups of related segments, which we call \emph{evidence components}, rather than for each segment alone.

\item \textbf{P2: Score in latent space, select in source space} ({\bf R4}).
Components are latent, but the output must be source text that a separate
reader can consume and analysts can audit. EviCompose keeps the attention
associations between components and source segments and uses them to project
component informativeness back onto the segments. Only complete source
segments are ever selected.

\item \textbf{P3: Treat the budget as a ceiling, not a target} ({\bf R2, R3}).
Because evidence is sparse, filling the budget mostly adds formulaic text
that dilutes the evidence. EviCompose ranks anchor retention and context
expansion by informativeness per token. It stops as soon as the retained
segments cover most of the estimated informativeness, which may happen well
before the budget is reached.
\end{itemize}

\textbf{Workflow.}
Figure~\ref{fig:framework} shows the workflow for one requester $i$. The input
is the LCH $\mathcal{H}_i$, flattened into $M_i$ source segments with their
session metadata, together with the effective budget $B_i$.

\emph{Evidence Organizer.}
\ding{172}~\emph{Segment encoding:} each source segment is encoded into a
vector ${h}_{iv}$ that combines its semantics with its temporal
position in the history.
\ding{173}~\emph{Evidence aggregation:} $K$ learnable evidence queries,
conditioned on the latest session, attend over all segments. They produce
$K$ evidence components together with a component--segment association
matrix $A_i$.
\ding{174}~\emph{Informativeness projection:} the organizer estimates the
informativeness of each component and distributes it to segments through
$A_i$, giving each segment an informativeness score $p_{iv}$.

\emph{Context Composer.}
\ding{175}~\emph{Operation ranking:} the composer forms two kinds of
candidate operations: retaining a segment as an anchor, and expanding a
retained anchor to its neighbors in the same session. It ranks both kinds in
a single list by informativeness per token.
\ding{176}~\emph{Budgeted allocation with coverage stopping:} it greedily
accepts operations in ranked order while they fit $B_i$. It stops once the
retained segments cover a share $q$ of the total informativeness.
\ding{177}~\emph{Serialization:} the retained segments are deduplicated and
restored to chronological order, giving the composed context
$\widetilde{\mathcal{H}}_i$, which the reader maps to a risk score.

Steps \ding{172}--\ding{174} operate on representations, and steps
\ding{175}--\ding{177} operate on source segments. The association matrix
$A_i$ is the bridge between the two. The expensive part of \ding{172},
encoding segment text with a frozen encoder, depends only on the segment
itself. It is computed once and cached, whereas the remaining steps are
lightweight and rerun whenever a requester's history changes
(\S\ref{sec:cost}).

\subsection{Evidence Organizer}
\label{sec:organizer}

The organizer assigns an informativeness score to every source segment. Its
key idea is to estimate informativeness for evidence components that gather
related segments across sessions, rather than for each segment in isolation.

\textbf{Segment encoding (\ding{172}).}
We encode each source segment $S_{iv}$ with a frozen BGE-M3
encoder~\cite{multi2024m3} and take its $\ell_2$-normalized CLS vector
$\mathbf{x}_{iv}$. A segment's role also depends on where it sits in the
history, for example whether it opens a session or occurs months before the
latest one. We therefore add a learned encoding of four temporal and
positional features $\boldsymbol{\tau}_{iv}$: chronological rank, log-scaled
elapsed days to the latest session, position within its session, and a
missing-timestamp flag.
\begin{equation}
\mathbf{h}_{iv} = \mathrm{Proj}(\mathbf{x}_{iv})
               + \mathrm{TimeEnc}(\boldsymbol{\tau}_{iv}) \in \mathbb{R}^{d},
\label{eq:seg}
\end{equation}
where Proj and TimeEnc are small feed-forward networks. These features let the model learn which temporal
relations matter without hard-coding a recency preference.

\textbf{Evidence aggregation (\ding{173}).}
Risk identification has no explicit query (R1), yet what is relevant in the
past often depends on the latest session. We therefore learn $K$ base
queries $\mathbf{q}_k$ and shift all of them by the latest-session
representation $\mathbf{r}_i$, the mean of $\mathbf{h}_{iv}$ over the
segments of session $L_i$. Each conditioned query attends over the
\emph{entire} history:
\begin{equation}
A_{ikv} = \operatorname*{softmax}_{v}\!\Big(
  \tfrac{(\mathbf{q}_k + W_r\mathbf{r}_i)^{\top}\mathbf{h}_{iv}}{\sqrt{d}}\Big),
\qquad
\mathbf{z}_{ik} = \sum_{v=1}^{M_i} A_{ikv}\,\mathbf{h}_{iv}.
\label{eq:agg}
\end{equation}
Each $\mathbf{z}_{ik}$ is a latent evidence component. Because the attention
ranges over all sessions, a single component can gather cues that are months
apart, such as the unpaid-wage complaint and the later housing dispute in
Figure~\ref{fig:motivation}. Different queries provide different aggregation
views. As in latent-query attention~\cite{lee2019set,jaegle2021perceiver}, we
normalize over segments rather than over queries, so several components can
share a segment. The association matrix $A_i \in \mathbb{R}^{K\times M_i}$
records which segments each component draws on, and the next step uses it to
return to the source text.

\textbf{Informativeness projection (\ding{174}).}
A segment is worth keeping if it contributes strongly to an informative
component. The organizer scores each component with a small MLP $g_\omega$
and distributes these scores to segments through their associations:
\begin{equation}
\omega_{ik} = \operatorname*{softmax}_{k}\big(g_\omega(\mathbf{z}_{ik})\big),
\qquad
p_{iv} = \sum_{k=1}^{K}\omega_{ik}A_{ikv}.
\label{eq:proj}
\end{equation}
We call $\omega_{ik}$ the \emph{component informativeness} and $p_{iv}$ the
\emph{segment informativeness}. Since $\boldsymbol{\omega}_i$ and each row of
$A_i$ sum to one, $\mathbf{p}_i$ is a distribution over the segments of the
history. The composer's stopping rule relies on this property
(\S\ref{sec:composer}). Note that $p_{iv}$ is a relative preservation score
within one history, not a calibrated risk probability.

\textbf{Learning from weak and partial supervision.}
No annotation states which segments should be kept. We have only
requester-level labels $y_i$, plus confirmed evidence for some positive
histories. The organizer learns from both.

\emph{Requester-level signal.}
An auxiliary classifier predicts $y_i$ from the organizer's outputs. Its
logit has an individual term and a joint term:
\begin{equation}
f^{\mathrm{aux}}_i = b
 + \underbrace{\sum_{v} p_{iv}\,\mathbf{u}^{\top}\mathbf{h}_{iv}}_{\text{individual segments}}
 + \underbrace{\sum_{k}\omega_{ik}\!\!\sum_{r\in\{s,c\}}\;
   \sum_{(v,w)\in\mathcal{P}^{r}_{i}}\!\!
   \mathbf{b}_{ikv}^{\top} D^{r}_{k}\, \mathbf{b}_{ikw}}_{\text{segment pairs within / across sessions}},
\label{eq:aux}
\end{equation}

\begin{figure}[t]
    \centering
    \includegraphics[width=\columnwidth]{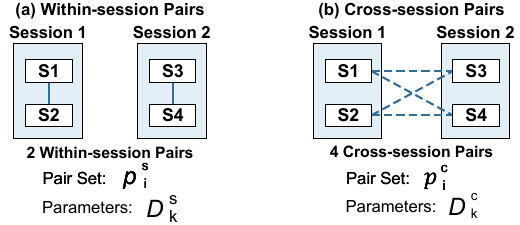}
\caption{Within-session (a) and cross-session (b) segment pairs in the
auxiliary objective, scored with separate diagonal matrices $D^{s}_{k}$
and $D^{c}_{k}$.}
    \label{fig:pair_terms}
\end{figure}

{\noindent where} $\mathbf{b}_{ikv} = A_{ikv}\mathbf{h}_{iv}$, and $\mathcal{P}^{s}_i$ and
$\mathcal{P}^{c}_i$ are the unordered segment pairs from the same session and
from different sessions, respectively. The $D^{r}_{k}$ are learned diagonal
matrices whose entries may take either sign. The individual term rewards
placing informativeness on segments that are indicative on their own. The
pair term rewards components that bring together segments whose
\emph{combination} is indicative, which is how an implicit risk emerges (R2).
Separate matrices for within- and cross-session pairs let the model weigh
these two kinds of relation differently. Because $D^{r}_{k}$ is diagonal,
both pair sums can be computed from per-session sums and sums of squares of
$\mathbf{b}_{ikv}$. They therefore cost $O(KM_id)$, and no pair matrix is
materialized. Class-weighted binary cross-entropy on
$\sigma(f^{\mathrm{aux}}_i)$ defines $\mathcal{L}_{C}$.
The two types of segment pairs are illustrated in
Figure~\ref{fig:pair_terms}.

\emph{Evidence signal.}
For the minibatch histories that contain confirmed evidence
($\mathcal{B}^{+}$), we pull the informativeness distribution toward the
confirmed segments $\mathcal{E}_i$:
\begin{equation}
\mathcal{L}_{\mathrm{evi}} = -\frac{1}{|\mathcal{B}^{+}|}
  \sum_{i\in\mathcal{B}^{+}} \frac{1}{|\mathcal{E}_i|}
  \sum_{v\in\mathcal{E}_i}\log(p_{iv}+\epsilon),
\qquad
\mathcal{L}_{\mathrm{org}} = \mathcal{L}_{C} + \lambda_{\mathrm{evi}}\,\mathcal{L}_{\mathrm{evi}},
\label{eq:loss}
\end{equation}
with $\mathcal{L}_{\mathrm{evi}} = 0$ when $\mathcal{B}^{+}$ is empty.
Uncertain and unannotated segments receive no target and are not treated as
negatives; they compete for informativeness only through normalization. The
frozen source encoder is not updated.

\subsection{Context Composer}
\label{sec:composer}

The composer turns segment informativeness into a context under budget
$B_i$. It decides which segments to retain as anchors, whether to add local
context around them, and when to stop.

\textbf{Candidate operations (\ding{175}).}
Using the windows of Eq.~\eqref{eq:prelim_window}, each segment $v$ yields up to two
operations. \emph{Anchor retention} adds $\mathcal{U}^{(0)}_{iv} = \{v\}$.
\emph{Context expansion} adds the same-session neighbors
$\Delta\mathcal{U}^{(1)}_{iv} = \mathcal{U}^{(1)}_{iv}\setminus\{v\}$ and
becomes eligible only after $v$ has been retained. We set $\ell_{\max}=1$:
when radius 2 was allowed, it was never selected before the stopping
condition was met.

\textbf{Informativeness per token.}
Segments differ in length, so the composer ranks operations by
informativeness per token. An anchor is valued by its own informativeness.
A neighbor $u$, however, should be valued by how much it supports
\emph{this particular} anchor, which $p_{iu}$ alone does not capture. We
therefore use the co-association
$C_i(v,u) = \sum_k \omega_{ik}A_{ikv}A_{iku}$, which is large when $u$ and
$v$ load on the same informative components:
\begin{equation}
\rho^{(0)}_{iv} = \frac{p_{iv}}{\mathrm{Len}_0(\{v\})},
\qquad
\rho^{(1)}_{iv} = \frac{\sum_{u\in\Delta\mathcal{U}^{(1)}_{iv}} C_i(v,u)}
                       {\mathrm{Len}_0(\Delta\mathcal{U}^{(1)}_{iv})},
\label{eq:rho}
\end{equation}
where $\mathrm{Len}_0$ counts the tokens of the chronologically ordered text,
including newline separators but excluding special tokens. Both operation
types are placed in a single ranking $P$; ties favor the earlier anchor and
then the lower level.

\textbf{Conservative expansion.}
Since $A_{ikv}\le 1$, we have $C_i(v,u)\le\min(p_{iv},p_{iu})$, and hence
$\rho^{(1)}_{iv}\le\max_{u\in\Delta\mathcal{U}^{(1)}_{iv}}\rho^{(0)}_{iu}$.
An expansion therefore never outranks retaining its most informative
neighbor as an anchor. It is accepted only to bring in neighbors that are
weak on their own but co-associated with an anchor that is already retained.
This conservatism is deliberate. A source segment often already contains
several speaker utterances, so many anchors are interpretable on their own.
Extra context should be paid for only when the co-association supports it.
In our data, expansion occurs in about 6\% of test histories.

\textbf{Budgeted allocation with coverage stopping (\ding{176}).}
Algorithm~\ref{alg:compose} scans $P$ in order. It accepts the first eligible
operation whose result, once deduplicated and tokenized with the reader's
tokenizer (including separators and special tokens), still fits $B_i$, and
then restarts the scan. Overlapping windows are charged only once: an
increment that is already covered adds no tokens but still marks its anchor
as expanded. The scan stops when no eligible operation fits, or when the
retained segments cover a share $q$ of the total informativeness, i.e.,
$\sum_{v\in\mathcal{S}} p_{iv} \ge q$.

Coverage stopping makes the budget a ceiling rather than a target. Because
$\mathbf{p}_i$ is a distribution, $q$ translates ``how much of the estimated
informativeness has been retained'' into a context length that adapts to
each history. When informativeness is concentrated on a few segments, the
composer stops early with a short context. When it is spread across
sessions, the composer continues until the budget binds. Going past the
coverage point would add mostly low-informativeness, formulaic exchanges.
This text consumes the reader's capacity and dilutes the retained evidence,
since models make poor use of information buried in long
inputs~\cite{liu2024lost,an2024make}. At a nominal budget of 4K, EviCompose uses
563 tokens on average. Removing coverage stopping at 2K raises Evidence
Recall from 78.2\% to 92.9\% but lowers AUPRC from 32.12\% to 23.79\%
(\S\ref{sec:ablation_results}).

\begin{algorithm}[t]
\caption{Budgeted allocation with coverage stopping}
\label{alg:compose}
\KwIn{Source segments of $\mathcal{H}_i$; $A_i$, $\boldsymbol{\omega}_i$,
      $\mathbf{p}_i$; budget $B_i$; coverage threshold $q$}
\KwOut{Composed context $\widetilde{\mathcal{H}}_i$}
Build operations $\{(v,0)\}\cup\{(v,1):\Delta\mathcal{U}^{(1)}_{iv}\neq\emptyset\}$
and rank them by Eq.~\eqref{eq:rho} into $P$\;
$\mathcal{S}\gets\emptyset$;\quad $a_v\gets -1$ for all $v$\;
\Repeat{no operation is accepted \textbf{or} $\sum_{v\in\mathcal{S}} p_{iv}\ge q$}{
  $(v,\ell)\gets$ first operation in $P$ with $\ell = a_v+1$ and
  $\mathrm{Len}\big(\mathrm{Serialize}(\mathcal{S}\cup\Delta\mathcal{U}^{(\ell)}_{iv})\big)\le B_i$\;
  \If{such an operation exists}{
    $\mathcal{S}\gets\mathcal{S}\cup\Delta\mathcal{U}^{(\ell)}_{iv}$;\quad
    $a_v\gets\ell$;\quad remove $(v,\ell)$ from $P$\;
  }
}
\Return $\mathrm{Serialize}(\mathcal{S})$\;
\end{algorithm}

\textbf{Serialization (\ding{177}).}
The retained set $\mathcal{S}^{*}_{i}$ is serialized as in
Eq.~\eqref{eq:prelim_composition}: complete source segments in chronological order,
without duplication or modification. Because selection may stop early, even
histories that already fit within $B_i$ can be shortened. The composed
context $\widetilde{\mathcal{H}}_i$ is fed to the reader, a fine-tuned
BGE-M3 encoder with a linear classification head.

\subsection{Data Model Implementation}
\label{sec:cost}

\textbf{Training.}
Training proceeds in three steps.
(i)~The organizer is trained on the training partition with
$\mathcal{L}_{\mathrm{org}}$, with the source encoder frozen.
(ii)~Reader training contexts are produced by five-fold cross-fitting: each
training history is composed by an organizer fitted on the other four folds.
Without cross-fitting, the organizer would compose histories whose evidence
labels it was trained on. The reader would then see cleaner contexts in
training than at test time. Held-out histories are composed by an organizer
fitted on the full training partition.
(iii)~The reader is trained on these fixed contexts. Composition is
discrete, so no gradient flows from the reader back to the organizer. One
organizer is shared across all budgets; only $B_i$ changes.

\textbf{Inference.}
At inference, EviCompose uses only the source text, session metadata, and
$B_i$; labels and evidence annotations are never used. The work splits into
an offline part and an online part. Encoding segment text with the frozen
encoder dominates the cost. Its output $\mathbf{x}_{iv}$ depends only on the
segment, so it is computed once when the segment is recorded and then cached.
When a requester returns with a new session, only the new segments are
encoded. The temporal features and steps \ding{173}--\ding{177} are then
recomputed over the cached vectors, because the latest session that
conditions the queries has changed.

\textbf{Cost.}
For a history of $M_i$ segments, the organizer costs $O(KM_id)$, including
the pair terms of Eq.~\eqref{eq:aux}. The composer sorts at most $2M_i$
operations in $O(M_i\log M_i)$ time. Each acceptance triggers a rescan, and
each feasibility check tokenizes the candidate union, so the composer's cost
grows with the number of accepted operations. Coverage stopping keeps this
number small for most histories. %

\section{Evaluation}
\label{sec:experiments}
In this section, we evaluate \textbf{EviCompose} on a real-world LCH dataset of public-service interactions. Weak-risk identification places three demands on the evaluation that differ from generic long-text classification. First, risk-positive requesters are sparse, so discrimination must be measured in a way that is not dominated by the negative class. Second, risk evidence occupies a tiny fraction of each history, so whether it survives context construction must be measured rather than assumed. Third, a longer input is not necessarily a better one, because the same weak evidence must then compete with more irrelevant content. We therefore evaluate identification quality together with the retention of confirmed risk evidence and the number of input tokens used, and we analyze where the gains arise.

Our evaluation addresses four research questions:
\begin{itemize}
 \item \textbf{RQ1:} How does EviCompose compare with the baselines
 for weak-risk identification across token budgets?
 \item \textbf{RQ2:} How effectively does EviCompose preserve
 confirmed risk evidence relative to the number of input tokens it uses?
 \item \textbf{RQ3:} How do EviCompose's components and design choices
 affect identification performance and evidence preservation?
 \item \textbf{RQ4:} What are EviCompose's inference time and memory
 costs compared with Recent Truncation?
\end{itemize}

\begin{table}[t]
    \centering
    \caption{Dataset statistics by partition.}
    \label{tab:dataset_split}
    \scalebox{0.8}{
    \begin{tabular*}{\columnwidth}{@{\extracolsep{\fill}}lrrr@{}}
        \toprule[1pt]
        \textbf{Feature \& statistic} & \textbf{Training} &
        \textbf{Validation} & \textbf{Test} \\
        \midrule[1pt]
        Requesters               & 16,587  & 3,555   & 3,555   \\
        Interactions             & 19,497  & 4,218   & 4,150   \\
        Source segments          & 523,136 & 111,593 & 110,759 \\
        Risk-positive requesters & 286     & 62      & 61      \\
        Confirmed evidence (1)   & 1,432   & 357     & 252     \\
        Uncertain evidence (U)   & 722     & 129     & 124     \\
        \bottomrule[1pt]
    \end{tabular*}}
\end{table}

\subsection{Experimental Setup}
{\noindent $\bullet$ \textbf{Implementation.}} We implement \textbf{EviCompose} in
Python with PyTorch, using frozen BGE-M3~\cite{multi2024m3} embeddings for
source segments. The organizer uses a hidden dimension of 64, eight evidence
queries, and a dropout rate of 0.1. It is trained for 15 epochs using AdamW
with a learning rate of $10^{-3}$, weight decay of 0.01, batch size of 64, and
evidence-loss weight $\lambda_{\mathrm{evi}}=0.3$. The organizer is shared
across token budgets, and the composer considers local neighborhoods with radii
of 0 and 1, with stopping threshold $q=0.85$. When radius 2 was also allowed,
it was never selected before the stopping condition was met. The downstream
reader consists of a pretrained BGE-M3 encoder and a linear classification
head. We first train the classification head with the encoder frozen for up to
50 epochs at a learning rate of $10^{-3}$. Training stops when the relative
change in mean training weighted binary cross-entropy remains below $10^{-4}$
for five consecutive epoch transitions. Both stages use AdamW, weight decay of
0.01, a global batch size of 64, and class-weighted binary cross-entropy, with
10\% linear warmup followed by linear learning rate decay. Reader fine-tuning
is conducted on two NVIDIA A100 80GB PCIe GPUs. We report full-model results
across three random seeds (41, 42, and 43) and conduct ablation studies at the
2K token budget with seed 42. We keep the hyperparameter configuration fixed
across token budgets and random seeds, varying only the designated factors in
each ablation.

\begin{figure}[t]
    \centering
    \includegraphics[width=\columnwidth]{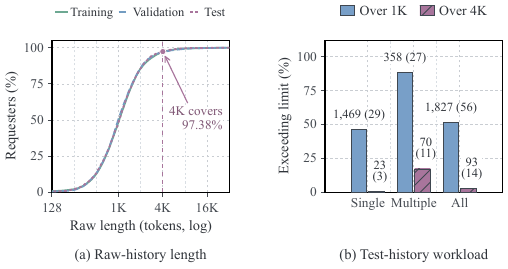}
    \caption{Raw-history length distributions and test workload.
    (a) Cumulative length distributions across dataset partitions.
    (b) Percentages of test histories exceeding 1K and 4K tokens
    within each group. Labels show requester counts, with
    risk-positive counts in parentheses. Single and Multiple
    denote one and at least two interactions, respectively.}
    \Description{The left panel shows history-length distributions
    on a logarithmic horizontal axis. The right panel compares
    the proportions exceeding token limits for single-interaction,
    multiple-interaction, and all test histories.}
    \label{fig:history_length_cdf}
\end{figure}

{\noindent $\bullet$ \textbf{Dataset.}} We use call transcripts collected from the Zhuhai 12345
Government Service Hotline Platform between April and October 2026. Service records are linked using consistently pseudonymized contact numbers to construct 23,697 requester-level LCHs comprising 745,488 source segments. Requester-level risk labels were assigned by service personnel at the time of service, with 409 requesters (1.73\%) labeled as risk-positive.
Table~\ref{tab:dataset_split} summarizes the dataset partitions and their
statistics.
Risk signals in this dataset are sparse at two levels. At the requester level,
fewer than two in a hundred requesters are risk-positive. At the segment level,
the 2,041 confirmed evidence segments account for only 0.27\% of all source
segments; in the test partition, 252 confirmed segments are spread across
110,759 source segments.

{\noindent $\bullet$ \textbf{Protocol and budgets.}} For retrospective risk
identification, we use a fixed requester-level split of approximately
70\%/15\%/15\% for training, validation, and testing, ensuring that all
interactions of each requester remain in the same partition. The partitions are
not chronologically separated; we discuss this choice in
Section~\ref{sec:exp_summary}.
We evaluate all methods under four nominal token budgets: 512, 1K, 2K, and 4K,
where 1K denotes 1024 tokens. Token lengths are measured using the BGE-M3
tokenizer. All methods follow the same budget policy: the effective budget
$B_i$ (Section~\ref{subsec:problem}) equals the nominal budget, except that it
is increased to 8K when an individual source segment exceeds the nominal
budget. In the rest of the paper, ``budget'' refers to the nominal budget.
Test-history statistics are summarized in
Figure~\ref{fig:history_length_cdf}(b). About half of the test histories
(1,827 of 3,555) exceed 1K tokens, and multi-interaction histories are longer
than single-interaction ones, with median lengths of 2,203 and 978 tokens.
Risk-positive histories are markedly longer: 56 of the 61 (91.8\%) exceed 1K
tokens, compared with 51.4\% of all test histories. Context construction
therefore matters most for the requesters that are most important to identify.

\begin{figure*}[t]
 \centering
 \includegraphics[width=\textwidth]{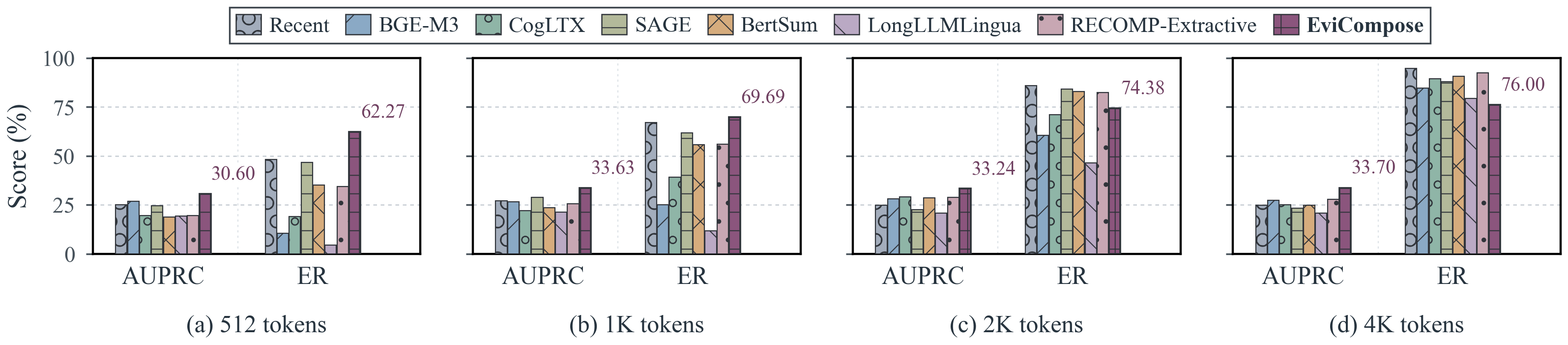}
 \caption{Comparison of EviCompose and baselines at (a) 512, (b) 1K,
 (c) 2K, and (d) 4K tokens. Each panel reports
 AUPRC and Evidence Recall (ER).}
 \label{fig:baseline_results}
\end{figure*}

Figure~\ref{fig:history_length_cdf}(a) shows similar history-length distributions
across the three partitions. The budgets range from a tight regime (512), in
which most long histories must be cut, to a loose one (4K), in which only
2.62\% of test histories exceed the budget. In particular, at 4K, Recent
Truncation retains the complete history for 97.38\% of test requesters and
thus serves as a near-full-history reference.

{\noindent $\bullet$ \textbf{Evaluation metrics.}}
Given the class imbalance, we use the area under the precision--recall curve
(AUPRC) as our primary classification metric; the expected AUPRC of a random
classifier equals the positive rate, which is 1.72\% on the test set. We also
report F1, computed at the decision threshold selected on the validation set.
We evaluate risk evidence preservation using Evidence Recall (ER). Let
$\mathcal E_i$ denote the set of confirmed evidence segments of requester $i$,
and $\mathcal S_i^{(B)}$ denote the set of source segments retained under
budget $B$. For $|\mathcal E_i|>0$, we define
$
 \mathrm{ER}_i(B)=
 \frac{|\mathcal E_i\cap\mathcal S_i^{(B)}|}
 {|\mathcal E_i|}.
$
Because evidence annotations are incomplete, ER measures only the retention of
confirmed evidence segments. ER is a necessary rather than a sufficient
indicator of a good context: an input containing the entire history attains
full ER but also retains all irrelevant content. We therefore interpret ER
together with the mean actual input length, that is, the average of
$\operatorname{Len}(\widetilde{\mathcal H}_i)$ over test requesters, and with
AUPRC.

{\noindent $\bullet$ \textbf{Baselines.}}
We compare \textbf{EviCompose} with two groups of context-management methods:
selection and retrieval methods, including BGE-M3 (dense top-$k$
retrieval)~\cite{multi2024m3}, CogLTX~\cite{ding2020cogltx},
SAGE~\cite{zhang2025sage}, and BertSum~\cite{liu2019text}; and compression
methods, including LongLLMLingua~\cite{jiang2024longllmlingua} and the
extractive variant of RECOMP~\cite{xu2024recomp}.
The two groups represent the two prevailing ways of fitting a long history into
a fixed budget: deciding which segments to keep, and shortening the content
that is kept. We also include Recent Truncation, which keeps the most recent
part of the history that fits the budget and reflects the common practice of
reviewing a requester's latest records. We report its results in
Figure~\ref{fig:token_efficiency}(b), Table~\ref{tab:efficiency}. The comparison uses the same requester split,
budget policy, and downstream BGE-M3 encoder with a linear classification head.
Each method's reader is trained separately on its constructed inputs under the
common training and model-selection protocol. Fixing the reader architecture
ensures that performance differences reflect how the context is constructed
rather than differences in reader capacity.

{\noindent $\bullet$ \textbf{Statistical reliability.}} Full-model results are reported as the mean and sample standard deviation
over three seeds. Ablations use a single seed, so we treat AUPRC differences
smaller than the full model's seed standard deviation at 2K (1.29 points) as
inconclusive.

{\noindent $\bullet$ \textbf{Computational efficiency.}}
We evaluate inference latency and memory usage, measuring source encoding,
context composition, and reader inference separately where applicable, and
directly measuring end-to-end latency. All measurements use one NVIDIA A100
80GB PCIe GPU, four CPU logical cores with four compute threads, FP32 with TF32
disabled, and a requester-level batch size of 1.

For a controlled comparison, we use seed 42 at the 1K token budget on a fixed
validation workload of 146 complete histories, sampled at random within six
raw-length strata without regard to prediction outcomes. Methods are measured
on the same physical GPU and CPU affinity. Where applicable, we distinguish
runs with and without cached source features for the current history.
The cached setting corresponds to steady-state operation on a hotline platform,
where each source segment can be encoded once when its call is archived and
reused whenever the requester's history is reviewed again.
Model loading and input disk I/O are excluded from request timing. We report
median (p50) and 95th-percentile (p95) end-to-end latency and process-local
peak GPU memory.

\subsection{Identification across Token Budgets}
\label{sec:main_results}

Figure~\ref{fig:baseline_results} compares the AUPRC of EviCompose with the
baselines across four token budgets. EviCompose achieves the highest AUPRC at
each budget, exceeding the strongest baseline by 3.70, 4.74, 4.14, and 5.93
percentage points at 512, 1K, 2K, and 4K tokens. These margins compare the
three-seed mean of EviCompose with single-run baseline scores; each of the
three seeds also exceeds the strongest baseline at every budget. In absolute terms, a mean AUPRC of 33.70\% at 4K
is about 19.6 times the random-classifier level of 1.72\%.

The margin is largest at 4K, the budget at which the baselines have the most
room. At this budget, Recent Truncation reads nearly complete histories, yet
EviCompose outperforms all baselines while using less than half of their input
length (Section~\ref{sec:evidence_results}). Giving the reader more of the
history therefore does not close the gap. This observation is consistent with
the sparsity of the evidence: when a few risk-bearing segments are embedded in
a long sequence of routine service content, the additional content dilutes
rather than strengthens the signal, and the reader benefits from a context in
which the evidence is concentrated.

\begin{figure}[t]
    \centering
    \includegraphics[width=\columnwidth]
        {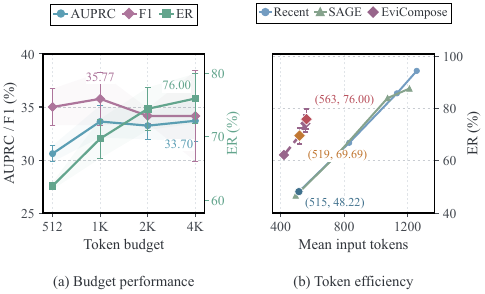}
    \caption{EviCompose performance and token efficiency.
    (a) AUPRC and F1 (left axis) and ER (right axis)
    across token budgets.
    (b) ER versus mean actual input length for EviCompose,
    Recent Truncation, and SAGE. Point labels give
    (tokens, ER percentage). EviCompose results are means
    over three seeds, with error bars showing sample
    standard deviations.}
    \Description{Two panels show budget-dependent
    performance and token efficiency. The left panel
    uses separate axes for AUPRC/F1 and ER. The right
    panel compares ER against mean actual input length.}
    \label{fig:token_efficiency}
\end{figure}

To further examine the effect of the token budget,
Figure~\ref{fig:token_efficiency}(a) reports the test performance of
EviCompose over three random seeds. Mean AUPRC is highest at 4K, reaching
$(33.70\pm1.95)\%$, while mean F1 is highest at 1K, reaching
$(35.77\pm2.49)\%$. Across the 1K--4K settings, mean AUPRC remains relatively
stable, ranging from $33.24\%$ to $33.70\%$, whereas ER steadily increases from
$62.27\%$ at 512 tokens to $76.00\%$ at 4K.
The plateau follows from coverage stopping. The mean actual input length of
EviCompose grows only from 519 tokens at 1K to 563 at 4K, so for most histories
the composer reaches its coverage target before the budget binds and produces
largely the same input under all three budgets. A larger budget is used mainly
by the long histories whose evidence cannot be covered within 1K; this raises
ER by 6.31 points while leaving the overall ranking quality almost unchanged.
Because F1 depends on a single decision threshold, it fluctuates more across
budgets than AUPRC, so we base budget comparisons on AUPRC.

\textbf{Where the gains arise.} To locate the gains, we group test requesters
by the number of interactions using the saved
predictions. On multi-interaction histories, which are longer and whose
evidence can be scattered across calls, EviCompose improves AUPRC over Recent
Truncation by 12.44 points at 1K and 10.29 points at 4K, compared
with 1.23 and 5.04 points on single-interaction histories.

The gain is thus concentrated on the histories where relevant content is
farthest apart, in line with the motivation for organizing evidence across
interactions. Even on single-interaction histories, most of which fit within
the budget, EviCompose remains ahead, indicating that its benefit is
not limited to fitting longer inputs but also comes from removing
low-relevance content.

\subsection{Evidence Preservation and Input Length}
\label{sec:evidence_results}

Figure~\ref{fig:baseline_results} compares the ER of EviCompose and the
baselines across four token budgets. EviCompose achieves the highest ER at 512
and 1K, reaching $62.27\%$ and $69.69\%$. At 2K, its ER is lower than that of
four baselines, and at 4K it is lower than that of all baselines, despite
EviCompose achieving the highest AUPRC at both budgets.
This reversal reflects how much of the history each method keeps rather than
how precisely it locates evidence. At large budgets, the baselines retain most
of each history; at 4K, Recent Truncation keeps the complete history for
97.38\% of test requesters, so a high ER follows almost by construction.

To further examine evidence preservation in relation to context cost,
Figure~\ref{fig:token_efficiency}(b) plots ER against the mean actual input
length. EviCompose uses the fewest input tokens of all methods at every budget;
at 2K and 4K, the baselines use between 1,074 and 1,260 tokens on average. At
4K, the mean input length of EviCompose is 563 tokens, compared with 1,258 for
Recent Truncation and 1,212 for SAGE, representing reductions of 55.2\% and
53.5\%. With these compact inputs, EviCompose achieves an ER of 76.00\% and the
highest reported mean AUPRC of 33.70\%.
Selected settings also allow comparison at similar mean input lengths. At the
1K budget, EviCompose achieves an ER of 69.69\% with an average of 519 tokens,
whereas Recent Truncation at the 512-token budget achieves 48.22\% with 515
tokens. At the same average input length, EviCompose therefore retains 21.47
points more confirmed evidence.

\textbf{Adaptive use of the budget.} The mean input length conceals how tokens
are distributed across requesters. At 4K, the composer stops before reaching
the budget for 99.9\% of test histories. Risk-positive histories receive
on average 1,037 tokens, compared with 555 for risk-negative ones,
so the additional tokens go mainly to the long histories in which positives
concentrate. The compact mean input therefore does not come from uniformly
shortening every history: EviCompose spends little context on short, routine
histories and more on histories whose evidence is spread out.
At larger budgets, several baselines achieve higher ER but consume more input
tokens. The ablation without coverage stopping
(Section~\ref{sec:ablation_results}) shows the same pattern within EviCompose:
filling the budget raises the mean input length from 566 to 1,138
tokens and ER from 78.2\% to 92.9\% at 2K, but lowers AUPRC from 32.12\% to
23.79\%. These observations characterize the trade-off between context
compactness, confirmed-evidence coverage, and downstream identification
quality.

\subsection{Ablation Study}
\label{sec:ablation_results}
\begin{figure}[t]
    \centering
    \includegraphics[width=\columnwidth]{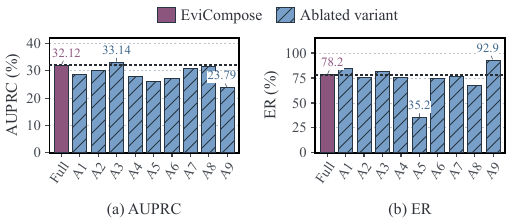}
    \caption{Test ablation results at a 2K-token budget with seed 42. Panels (a) and (b) report AUPRC and ER, respectively. Dotted lines indicate the full-model values: 32.12\% AUPRC and 78.2\% ER. A1: w/o latest conditioning; A2: w/o time/position; A3: w/o both; A4: single query; A5: w/o evidence loss; A6: uniform weights; A7: anchors only; A8: independent interactions; A9: w/o coverage stopping.}
    \label{fig:ablation}
\end{figure}

We examine nine variants at the 2K budget with seed 42
(Figure~\ref{fig:ablation}), comparing each with the full model. Except for A7,
all variants come from the same execution batch as the full model.

\textbf{Conditioning and temporal information.}
Removing latest-interaction conditioning~(A1) reduces AUPRC from $32.12\%$ to
$28.78\%$, while ER increases from $78.2\%$ to $84.2\%$.
Without the latest interaction as a reference, the organizer favors segments
that resemble risk evidence in general, which raises ER, but these segments are
less related to the requester's current situation, and identification
degrades. This is the same divergence between ER and AUPRC observed in RQ2.
Removing temporal and positional features~(A2) reduces AUPRC to $30.12\%$ and
ER to $75.6\%$. Removing both~(A3) yields an AUPRC of $33.14\%$ and an ER of
$81.9\%$; the AUPRC difference from the full model ($+1.02$ points) is within
the seed standard deviation, so we regard A3 as on par with the full model.
The two mechanisms therefore help only when used together. One explanation is
that latest-interaction conditioning specifies what to look for, while temporal
and positional features indicate how earlier segments relate in time to the
latest interaction; either signal alone shifts the selection in a way from
which the reader does not benefit.

\textbf{Evidence supervision and component organization.}
Removing evidence supervision~(A5) lowers AUPRC from $32.12\%$ to $25.95\%$ and
ER from $78.2\%$ to $35.2\%$, the largest ER decrease among the variants.
With only 286 risk-positive requesters in training, requester-level labels
provide little information about which segments carry risk; confirmed-evidence
annotations supply this information directly. Without them, the organizer
retains less than half of the confirmed evidence kept by the full model.
The single-query~(A4) and uniform-weight~(A6) variants lower AUPRC by 4.30 and
4.98 points, to $27.82\%$ and $27.14\%$, while their ERs ($76.0\%$ and
$74.9\%$) remain within 3.3 points of the full model.
These variants retain nearly the same confirmed evidence yet identify risk
markedly worse. Identification therefore depends not only on whether evidence
is retained but also on which other content accompanies it and how strongly
each part is weighted. Multiple queries allow different kinds of risk-related
content to be captured separately and learned weights determine which
dominate the composed input.

\textbf{Local context, cross-interaction organization, and stopping.}
Anchor-only selection~(A7) obtains an AUPRC of $30.73\%$, compared with
$32.12\%$ for the full model. Context expansion is triggered for only about 6\%
of test histories, and this difference is comparable to the standard deviation
of the full model across seeds at 2K ($1.29$ points), so we do not treat it as
a reliable gain from expansion. Organizing each interaction independently~(A8) mainly reduces evidence
retention: ER falls from $78.2\%$ to $67.2\%$, whereas AUPRC changes only
slightly ($32.12\%$ to $31.72\%$), within run-to-run variation in both the
single- and multi-interaction groups.
Disabling coverage stopping~(A9), so that segments are added until the budget
is filled, raises ER to $92.9\%$ but lowers AUPRC to $23.79\%$, the largest
AUPRC decrease among the variants.

The additional segments are mostly routine content that dilutes the retained
evidence, which mirrors the comparison with near-full histories at the 4K
budget (Figure~\ref{fig:baseline_results}(d)).
Retaining more confirmed evidence therefore does not by itself improve
identification; knowing when to stop is as important as knowing what to keep.

\subsection{Computational Efficiency}
\label{sec:efficiency_results}
Table~\ref{tab:efficiency} jointly reports identification performance and
inference cost at the 1K token budget. Compared with Recent Truncation,
EviCompose improves AUPRC by 6.62 percentage points and ER by 2.75 percentage
points, while requiring additional computation and memory. With cached source
features, median latency increases from 70~ms to 98~ms, and p95 latency increases
from 88~ms to 683~ms. Peak GPU memory also increases from 2.7~GB to 4.9~GB.
The small ER gap relative to the large AUPRC gap again indicates that the
improvement comes mainly from what the composed context excludes, not only from
the evidence it retains.

Source-feature caching reduces EviCompose's median latency by 79.5\% and p95
latency by 70.3\% relative to its uncached configuration. It avoids source
re-encoding while retaining context composition and reader inference. Thus,
caching substantially reduces the latency overhead, although EviCompose remains
more costly than Recent Truncation, particularly at the 95th percentile.

The p95 gap is driven by the longest histories. Across the six length strata of
the workload, the cached median latency of EviCompose rises from 36~ms
in the shortest stratum to 1,214~ms in the longest, because the organizer
processes all source segments of a history and the number of candidates the
composer examines grows with history length. The cost of Recent Truncation is
bounded by the budget and therefore largely independent of history length
(median 42--74~ms up to 16K tokens). In retrospective review, where a
requester's history is examined after a call is archived, the overall cached
p95 latency remains below one second (683~ms), with only the few histories
longer than 16K tokens taking several seconds, and peak memory fits
comfortably on a single commodity GPU.

\begin{table}[t]
    \centering
    \caption{Performance and inference cost at the 1K token.}
    \label{tab:efficiency}
    \small
    \setlength{\tabcolsep}{2pt}
    \begin{tabular*}{\columnwidth}
        {@{\extracolsep{\fill}}lrrrrr@{}}
        \toprule
        \textbf{Method}
        & \shortstack{\textbf{AUPRC}\\(\%)}
        & \shortstack{\textbf{ER}\\(\%)}
        & \shortstack{\textbf{p50}\\(ms)}
        & \shortstack{\textbf{p95}\\(ms)}
        & \shortstack{\textbf{GPU}\\(GB)} \\
        \midrule
        Recent Truncation
        & 27.01 & 66.94 & 70 & 88 & 2.7 \\
        \shortstack[l]{EviCompose (cached)}
        & 33.63 & 69.69 & 98 & 683 & 4.9 \\
        \shortstack[l]{EviCompose (uncached)}
        & 33.63 & 69.69 & 478 & 2,300 & 4.9 \\
        \bottomrule
    \end{tabular*}

    \smallskip
    \parbox{\columnwidth}{\footnotesize
    GPU: peak memory. AUPRC/ER: test set (EviCompose: three-seed mean).
Latency/memory: seed 42, 146 validation histories.}
\end{table}

\subsection{Summary and Trade-offs}
\label{sec:exp_summary}
Three observations emerge from the experiments. First, for weak risk signals, a
larger context is not a better context: EviCompose outperforms near-full
histories at 4K with less than half of their input length, and filling the
budget within EviCompose itself sharply lowers AUPRC. Second, evidence
retention is necessary but not sufficient: variants and baselines with similar
or higher ER can still identify risk markedly worse, so the composition of the
context matters beyond coverage. Third, the gains concentrate on LCHs, which is where risk-positive requesters are concentrated.
The partitions are split by requester rather
than by time, which matches the retrospective-review setting but does not test
robustness to temporal drift. All results come from a single hotline platform,
and evidence annotations are incomplete, so ER is a lower bound on true
evidence retention. Finally, we fix the reader to isolate the effect of context
construction; evaluating EviCompose with other readers is left for future work.

\section{CONCLUSION}
\label{sec:conclusion}

We presented EviCompose, a framework for constructing compact evidence contexts from long-span, cross-session public-service
histories under limited token budgets. It jointly allocates evidence anchors and nested local context according to evidence value per token, and ends composition once the retained segments account for most of the estimated priority. Experiments on a real-world datasets with 23,697 requester histories show that EviCompose achieves the highest AUPRC
with the least token usage compared to SOTA solutions.

\bibliographystyle{ACM-Reference-Format}
\bibliography{ref}

\end{document}